\documentclass[aps,twocolumn,showpacs,raggedbottom,eprint,superscriptaddress,10pt,longbibliography,floatfix]{revtex4-2}

\usepackage{graphicx}
\usepackage{amsmath}
\usepackage{amssymb}
\usepackage{braket}
\usepackage{bbm}
\usepackage{subcaption}
\usepackage{ragged2e}
\usepackage{xcolor}
\usepackage{hyperref}
\hypersetup{
	colorlinks=true,
	linkcolor=blue,
	filecolor=blue,
	citecolor = blue,      
	urlcolor=blue,
}

\usepackage{dcolumn}

\newcommand{\ustuttgartIII}{Institute for Theoretical Physics III and Center for Integrated Quantum Science and Technology,
University of Stuttgart, 70550 Stuttgart, Germany}

\newcommand{\achen}{Institute for Quantum Information, RWTH Aachen University, 52074 Aachen, Germany} 

\newcommand{\julich}{Institute for Theoretical Nanoelectronics (PGI-2), Forschungszentrum Jülich, 52428 Jülich, Germany}

\makeatletter
\long\def\@makecaption#1#2{%
  \vskip\abovecaptionskip
  \begingroup
    \small
    \justifying
    \noindent
    \text{#1.} #2\par
  \endgroup
  \vskip\belowcaptionskip
}
\makeatother

\begin{document}

\title{Measurement-Free Quantum Error Correction of Erasure Errors}

\author{Gina Warttmann}
\affiliation{\ustuttgartIII}

\author{Katharina Brechtelsbauer}
\affiliation{\ustuttgartIII}

\author{  Markus Müller}
\affiliation{\achen}
\affiliation{\julich}

\author{Hans Peter Büchler}
\affiliation{\ustuttgartIII}

\date{\today}

\begin{abstract}

In this work, we derive a fault-tolerant and measurement-free framework for quantum error correction of erasure errors. 
It is based on the [[4, 1, 2]] code, combined with detection units flagging erasures and transformation units converting them into Pauli errors. 
We construct an explicit quantum error correction circuit, an encoding circuit preparing an arbitrary logical state, and a universal gate set and verify their fault tolerance.
Using numerical simulations, we characterize their logical noise model via Kraus channels, and find break-even points within the range of experimentally relevant error rates. 
The erasure-free logical qubits can serve as the lowest level of a concatenated architecture, with a standard error correction scheme correcting remaining Pauli errors on higher levels. 

\end{abstract}

\maketitle

\section{\label{sec: introduction} Introduction}
Quantum error correction (QEC) provides a promising framework for developing quantum algorithms that are robust against noise and is essential for achieving fault-tolerant quantum computing \cite{campbell_2017}. 
It enables the detection and correction of errors that occur during the implementation of quantum operations by encoding information into logical qubits \cite{gottesman_phd_1997, preskill_2018}.
Recent experiments show great progress in implementing QEC codes on trapped-ion quantum processors \cite{huang_2024, tham_2026}, superconducting architectures \cite{google_below_threshold_2025,lacroix_2025}, and neutral-atom platforms \cite{chung_2025, bluvstein_2026}.
To realize computations on logical qubits, a universal gate set is required, but no QEC code supports a transversal universal logical gate set \cite{eastin_2009}.
Hence, it is a key challenge to find such a universal gate set for specific QEC codes.
Promising strategies to implement logical gates are magic state injection \cite{bravyi_2005, postler_2022}, state teleportation \cite{anderson_2024}, and code switching \cite{anderson_2014, pogorelov_2025}. 
Many of these approaches rely on mid-circuit measurements, which are technically challenging and costly on many platforms, such as Rydberg atoms and trapped ions. 
On these platforms, they are time-consuming and have high error rates, limiting the success probability of QEC protocols \cite{graham_2023, google_below_threshold_2025, pogorelov_2025, postler_2022}.
An alternative approach is measurement-free QEC \cite{aharonov_2008, perlin_2023, heußen_2024, veroni_2024, yingkai_2025, butt_2025}. 
Instead of measuring qubits during the implementation of a logical operation, information is encoded in ancilla qubits controlling coherent feedback.
Afterwards, these ancillas are reset and reused or replaced by fresh ones to remove entropy from the system. 
However, measurement-free strategies typically require more quantum gates to implement feedback operations, such that higher gate fidelities are necessary to reach break-even. 
To optimize the threshold and to develop useful QEC strategies, the QEC protocols are usually adapted to the noise model of the relevant platform \cite{brechtelsbauer_2025, veroni_2024}. 

Neutral-atom platforms with Rydberg atoms trapped in optical tweezers offer a promising setup for quantum computing \cite{henriet_2020,ma_2022, graham_2022, bluvstein_2024, unnikrishnan_2024,pucher_2024,cao_2024,pichard_2024, SalesRodriguez_2025, manetsch_2025}, as tweezer arrays allow flexible geometries and reshuffling of atoms, leading to high connectivity \cite{bluvstein_2022}. 
Recently, arrays with thousands of qubits have been demonstrated \cite{manetsch_2025}, since the atomic arrays can easily be scaled up.
Besides other possibilities \cite{young_2020,jenkins_2022, schine_2022, unnikrishnan_2024}, hyperfine ground states are used to encode qubit states. 
Consequently, single-qubit operations can be implemented by using 
a microwave or radio-frequency field.
A major advantage of neutral-atom platforms is their ability to implement two- and multi-qubit quantum gates through the Rydberg blockade mechanism, which enables tunable interactions between individual atoms.
By now, very high single- and two-qubit gate fidelities have been experimentally achieved \cite{ma_2022, nikolov_2023, evered_2023, senoo_2026, evered_2026}.
The fault tolerance threshold of the surface code has thus been exceeded. 
Additionally, the first experimental realizations of a three-qubit CCZ gate on neutral-atom platforms have been presented \cite{levine_2019, evered_2023}. 
Entangling two- and multi-qubit gates are essential for implementing measurement-free feedback operations, such that neutral-atom setups offer promising platforms for the realization of fault-tolerant, measurement-free QEC protocols. 
On such platforms, errors caused by leakage into states outside the computational subspace, e.g., by spontaneous decay of the Rydberg state, and atom loss play a significant role \cite{knill_1996, du_preskill_1998}. 
As these errors can be detected by hardware, their qubit location is known \cite{wu_2022, zhang_2026} and they are referred to as erasure errors \cite{grassl_1997}.
Knowledge of the error location can be exploited to reduce the resources required for erasure correction, since only four physical qubits are necessary and sufficient to encode one logical qubit and to correct one erasure \cite{grassl_1997, gottesman_phd_1997}. 

It has been shown that converting errors into erasures can increase the threshold for QEC \cite{levine_2024, gu_2025, cong_2022, baranes_2026} and erasure-based error correction has recently been demonstrated experimentally \cite{scholl_2023, ma_2023, bluvstein_2026}. 
A leakage detection unit can be implemented to detect leakage errors, mapping the information about whether a data qubit is within the code space to the state of an ancilla qubit \cite{du_preskill_1998, stricker_2020}. 
For neutral-atom platforms, an extended version of the detection unit can in addition provide refilling of atoms and conversion of erasure errors to Pauli noise \cite{chow_TU_2024}. 

In this work, we develop strategies for measurement-free QEC of erasure errors.
In particular, we design measurement-free protocols to achieve fault tolerance in the presence of erasure errors and propose fault-tolerant circuits to implement a universal logical gate set.
Inspired by the Rydberg quantum computing platform, we assume that two- and multi-qubit gates introduce erasure errors at a physical error rate $p$, while other types of errors are negligible. 
This toy model allows us to provide a proof of principle of measurement-free QEC of erasure errors. 
To detect and correct erasures, we use the [[4, 1, 2]] erasure-correcting quantum code.
It encodes one logical qubit into four physical qubits and allows the detection of one error. 
In combination with the knowledge of the location, this error can be corrected. 
Here, we present an explicit QEC circuit capable of the fault-tolerant detection and correction of one erasure as well as an encoding circuit to prepare an arbitrary logical state.
Furthermore, we design protocols to implement the universal gate set, consisting of the logical CNOT$_{\scriptscriptstyle L}$, the Hadamard, the $S_{\scriptscriptstyle L}$, and the $T_{\scriptscriptstyle L}$ gate.
We construct the fault-tolerant Hadamard gate via state teleportation similar to Ref.~\cite{butt_2026}, and develop fault-tolerant protocols for measurement-free magic state injection to implement the $S_{\scriptscriptstyle L}$ and the $T_{\scriptscriptstyle L}$ gate. 
We verify the fault tolerance of all proposed circuits, numerically determine the break-even points below which our QEC protocols become profitable, and characterize the logical noise model of the proposed operations via Kraus channels. 
We find that the break-even points lie within the range of experimentally relevant physical error rates. 
Our erasure-free logical qubits of the [[4, 1, 2]] code with their suppressed logical error rates are intended as the lowest level of a concatenated architecture.
Combined with a standard QEC scheme, such as the surface or color code, which corrects the remaining Pauli errors, this yields a complete architecture for universal fault-tolerant quantum computation.

The remainder of this work is structured as follows. 
Sec.~\ref{sec: overview} provides an overview of the basic requirements for fault-tolerant, measurement-free QEC of erasure errors.
In Sec.~\ref{sec: circuits}, we present the encoding circuit, the QEC circuit, the toolbox for erasure correction, and the circuits of the universal logical gate set. 
We analyze the logical noise model of all presented circuits in Sec.~\ref{sec: noise model} and conclude our work with Sec.~\ref{sec: conclusion}.

\begin{figure*}[]
    \centering
    \includegraphics[width=\textwidth]{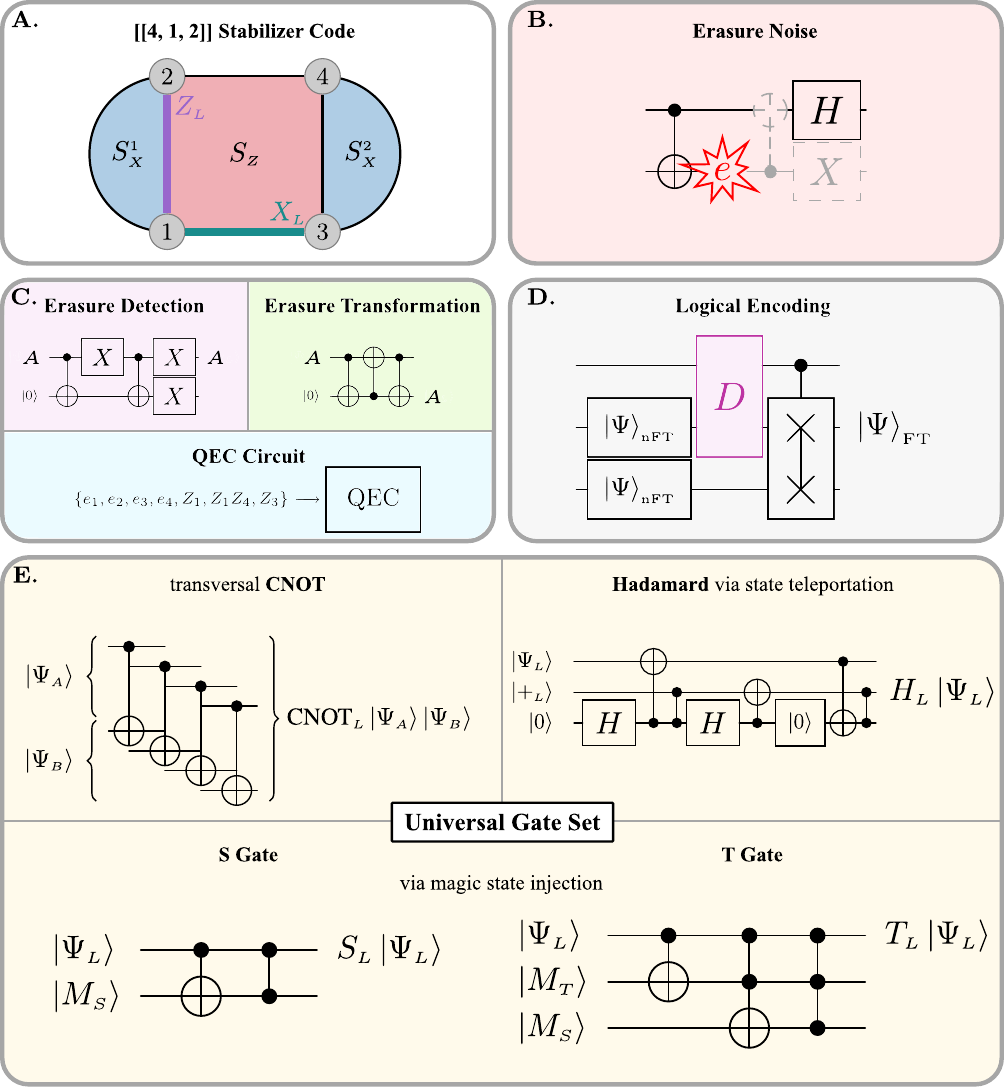}
\caption{Overview of the basic ingredients required for fault-tolerant quantum computing in the presence of erasure noise. 
We work with the [[4, 1, 2]] stabilizer code, shown in Panel \textbf{A.}, with three stabilizers.  
Panel \textbf{B.} illustrates our noise model, for which we assume that two- and multi-qubit gates induce erasure errors, and gates acting on erased qubits are not applied.
In Panel \textbf{C.}, the basic tools required for erasure detection and correction are presented.
We implement the detection unit, highlighted in purple, which flips an ancilla qubit in case the corresponding data qubit $A$ is erased.
The transformation unit, shown in green, converts erasure errors into Pauli noise.
These two circuits lay the foundation for constructing a QEC circuit capable of fault-tolerant detection and correction of erasure noise. 
As indicated in light blue, our QEC circuit detects and corrects incoming correctable errors $E \in \{ e_{\scriptscriptstyle 1}, e_{\scriptscriptstyle 2}, e_{\scriptscriptstyle 3}, e_{\scriptscriptstyle 4}, Z_{\scriptscriptstyle 1}, Z_{\scriptscriptstyle 1}Z_{\scriptscriptstyle 4}, Z_{\scriptscriptstyle 3}\}$ as well as all single erasures $e$ occurring during its implementation. 
Furthermore, we design a circuit for fault-tolerantly encoding an arbitrary state on the logical level.
Panel \textbf{D.} illustrates the underlying concept of this encoding procedure. 
Finally, as shown in Panel \textbf{E.}, we implement the universal logical gate set $\{{CNOT_{\scriptscriptstyle L}, H_{\scriptscriptstyle L}, S_{\scriptscriptstyle L}, T_{\scriptscriptstyle L}}\}$ using the shown fault-tolerant strategies.
}
    \label{fig: überblick}
\end{figure*}

\section{\label{sec: overview} Overview of Quantum Error Correction of Erasure Errors}
This section provides an overview of the main components required for the error correction of erasure errors, as illustrated in Fig.~\ref{fig: überblick}.
First, we present the [[4, 1, 2]] erasure-correcting stabilizer code, which will be used throughout this work.  
Then, we define our noise model. 
Next, we explain how erasures are detected and converted into Pauli noise.
Additionally, we embed the concept of fault tolerance in this setting. 
Finally, we discuss strategies for implementing a universal gate set. 

\subsection{\label{subsec: setup} Setup}
Our goal is to provide logical qubits with reduced error rates by detecting and correcting erasure errors. 
Such qubits can be used in the lowest step of QEC to achieve fully fault-tolerant and scalable quantum computation protocols. 
This relies on the ability to implement an encoding of a logical state, a QEC protocol, and a universal gate set. 
In contrast to most common strategies, we design measurement-free circuits to avoid mid-circuit measurements.  

We use the four-qubit [[4, 1, 2]] code as the smallest quantum code correcting one erasure error and encoding one logical qubit into four physical ones. 
This code has distance $d=2$, meaning that it is only an error-detecting code. 
However, if the location of the error is known, as in the case of erasures, it can be corrected as well.
The code is generated by the three stabilizers 
\begin{align}
    \label{eq: stabilizers}
    \begin{split}
        & S_{\scriptscriptstyle X}^{\scriptscriptstyle 1} = X_{\scriptscriptstyle 1}X_{\scriptscriptstyle 2}, ~~~ S_{\scriptscriptstyle X}^{\scriptscriptstyle 2} = X_{\scriptscriptstyle 3}X_{\scriptscriptstyle 4} \\
        & S_{\scriptscriptstyle Z} = Z_{\scriptscriptstyle 1}Z_{\scriptscriptstyle 2}Z_{\scriptscriptstyle 3}Z_{\scriptscriptstyle 4},
    \end{split}
\end{align}
as shown in Panel \textbf{A.} of Fig.~\ref{fig: überblick}.
The logical operators $X_{\scriptscriptstyle L} = X_{\scriptscriptstyle 1}X_{\scriptscriptstyle 3}$ and $Z_{\scriptscriptstyle L} = Z_{\scriptscriptstyle 1}Z_{\scriptscriptstyle 2}$ are transversal, and each acts on one side of the plaquette.

Throughout this work, we label code blocks, each forming a logical qubit, by capital letters $A$, $B$, and $C$.
The four data qubits of a block are labeled by the corresponding subscripted symbols, i.e., $A_{\scriptscriptstyle 1}$ to $A_{\scriptscriptstyle 4}$ for block $A$. 
The ancilla qubits of the detection and transformation units are labeled $d_{\scriptscriptstyle i}$ and $t_{\scriptscriptstyle i}$, where $i$ refers to the corresponding data qubit.
Syndrome qubits used for the $S_{\scriptscriptstyle X}^{\scriptscriptstyle 1}$, $S_{\scriptscriptstyle X}^{\scriptscriptstyle 2}$ and $S_{\scriptscriptstyle Z}$ stabilizer extractions are denoted as $a_{\scriptscriptstyle x}^{\scriptscriptstyle 1}$, $a_{\scriptscriptstyle x}^{\scriptscriptstyle 2}$ and $a_{\scriptscriptstyle z}$, respectively. 
The ancilla qubits of an auxiliary register $a$, used for the extraction of logical operators, are numbered $a_{\scriptscriptstyle 1}$, $a_{\scriptscriptstyle 2}$, and so on.
These logical operators carry the qubit index as a subscript and, where several blocks are involved, the block label as a superscript, e.g., $X_{\scriptscriptstyle L}^{\scriptscriptstyle A} = X_{\scriptscriptstyle 1}^{\scriptscriptstyle A}X_{\scriptscriptstyle 3}^{\scriptscriptstyle A}$.    
Remaining ancilla qubits are numbered according to their appearance in the circuit.

\subsection{\label{sub: noise model} Noise Model}
In this work, we consider the occurrence of erasure errors during quantum computations. 
In contrast to Pauli noise, an erasure removes the qubit from the computational subspace, and the hardware can detect its location. 
Motivated by neutral-atom Rydberg platforms, we consider a toy model to derive strategies for detecting, converting, and correcting erasure errors. 
Initially, we assume that single-qubit gates are erasure-free and that an $n$-qubit gate with $n \geq 2$ fails with probability $p$, independent of the input state.
Each failure induces one erasure on one of the involved qubits. 
Thus, each qubit participating in a two- or multi-qubit gate is erased with probability $p/n$.
Physically, this corresponds, for example, to the qubit escaping from its optical trap. 
Furthermore, we assume that all subsequent gates involving the erased qubit act trivially, as illustrated in Panel \textbf{B.} of Fig.~\ref{fig: überblick}.
This means that for simulating faulty circuits, we remove all gates acting on erased qubits from the circuit. 
Our noise model is sufficient to provide a proof of principle that measurement-free QEC of erasure errors is feasible.

\subsection{\label{sub: DU TU} Erasure Detection, Erasure Conversion and Fault Tolerance}
In order to correct the consequences of erased qubits, we detect erasure errors $e$ and convert them into Pauli noise. 
As proposed in Refs. \cite{gottesman_phd_1997, du_preskill_1998}, we follow a circuit-based strategy by implementing a detection unit, which is shown in Panel \textbf{C.} of Fig.~\ref{fig: überblick}.
The detection unit maps the information about whether a data qubit is within the code space to the two computational states of an ancilla qubit.
If data qubit $A$ is erased, the detection ancilla $d$, initialized in state $\ket{0}$, is flipped to $\ket{1}$ to flag an erasure error. 

For neutral-atom platforms, an additional SWAP gate can provide refilling of atoms \cite{chow_TU_2024}. 
Such a transformation unit replaces the original data qubit $A$ with a fresh transformation qubit $t$ initialized in state $\ket{0}$ from a reservoir, as shown in Panel \textbf{C.} of Fig.~\ref{fig: überblick}.
After the transformation unit has been applied, qubit $t$ serves as the data qubit for the remainder of the computation.
In case qubit $A$ was lost, this erasure is converted into Pauli-X, -Y, and -Z errors.
This means we can subsequently measure the stabilizers of the code to detect the resulting Pauli errors. 
By combining the information encoded in the detection qubits $d$ and in the syndrome qubits $a_{\scriptscriptstyle x}^{\scriptscriptstyle 1}$, $a_{\scriptscriptstyle x}^{\scriptscriptstyle 2}$, and $a_{\scriptscriptstyle z}$ from the extraction of the three stabilizers from Eq. \eqref{eq: stabilizers}, we can unambiguously determine the type of Pauli error to which a single erasure has been converted and correct it by coherent quantum feedback implemented by conditioned gates. 

The main idea of fault tolerance is to prevent errors from propagating across different code blocks and accumulating into logical errors during quantum computations. 
To achieve this, we design a QEC circuit in Subsec.~\ref{sub: QEC circuit} and a fault-tolerant logical universal gate set in Subsec.~\ref{sub: FT gates}.
However, erasures on ancilla qubits, e.g., during syndrome extractions, might spread to Pauli errors on data qubits. 
Note that the [[4, 1, 2]] code can detect and correct certain Z errors using the erasure information from the detection units and the X stabilizer syndromes. 
Fault-tolerance therefore requires that the Pauli errors resulting from erasures are correctable.
Hence, we design all circuits such that only the three Pauli errors $Z_{\scriptscriptstyle 1}$, $Z_{\scriptscriptstyle 1}Z_{\scriptscriptstyle 4}$, and $Z_{\scriptscriptstyle 3}$ occur on the corresponding data qubits.   
As a consequence, in addition to erasures $e$ on all qubits of the circuit, the QEC circuit will correct these incoming errors as symbolized in blue in Panel \textbf{C.} of Fig.~\ref{fig: überblick}.

\subsection{\label{sub: uni gate set}Universal Gate Set}
To perform quantum algorithms, a universal gate set is required. 
In this work, we consider the set consisting of the CNOT, Hadamard, S, and T gates, of which only the CNOT gate is transversal on the [[4, 1, 2]] code.
It can be obtained by applying physical CNOT gates to every pair of data qubits in the two code blocks, see Panel \textbf{E} of Fig.~\ref{fig: überblick}. 
A decisive difference from standard QEC is that transversal gates of an erasure-detecting and -correcting code are not natively fault-tolerant.
Erasure errors affecting one code block may induce errors on other code blocks, making appropriate feedback essential, as explained in Subsubsec.~\ref{subsub: ft cnot}.
As illustrated in Panel \textbf{E.} of Fig.~\ref{fig: überblick}, we employ state teleportation to implement the logical Hadamard gate and magic state injection to implement the S and T gates, as discussed in Subsec.~\ref{sub: FT gates}.

\section{\label{sec: circuits}Fault-Tolerant Circuits}

In this section, we present the measurement-free circuits implementing the encoding of an arbitrary logical state $\ket{\Psi_{\scriptscriptstyle L}}$, the QEC circuit, and the logical gates. 
Furthermore, we introduce a toolbox for correcting erasure errors that can be adapted to other quantum codes. 
We numerically verify fault tolerance for all presented circuits by simulating all possible noise patterns in which one erasure occurs after a two- or multi-qubit gate.

\subsection{\label{sub: FT encode}Fault-Tolerant Encoding}
The concept of fault-tolerantly encoding an arbitrary logical state $\ket{\Psi_{\scriptscriptstyle L}} = \alpha\ket{0_{\scriptscriptstyle L}} + \beta\ket{1_{\scriptscriptstyle L}} $ is shown in Panel \textbf{D.} of Fig.~\ref{fig: überblick}, and the full circuit is provided in Fig.~\ref{fig: encoder} in Appendix~\ref{app: circuits}. 
Because erasures provide knowledge about their location, we can immediately determine whether the encoding was successful.
Hence, we introduce detection and transformation units to detect and convert erasures.
To prepare code block $A$ fault-tolerantly in the desired logical state, two code blocks $A$ and $B$ are independently prepared in this logical state.
In the case an erasure is detected on code block $A$, we swap the state of code block $B$ onto block $A$.
To achieve fault tolerance, it suffices to detect single erasures, which lead to either a single erasure with Pauli errors or multiple Pauli errors that corrupt the output state of code block $A$.
Consequently, we need to detect erasures on data qubits $A_{\scriptscriptstyle 1}$ and $A_{\scriptscriptstyle 3}$ with detection units and convert them with transformation units. 
If a detection unit flags an erasure, it triggers four conditioned SWAP gates. 
These gates swap the correctly encoded state from code block $B$ onto code block $A$. 
Consequently, block $A$ fault-tolerantly encodes the desired logical state after the implementation. 

\subsection{\label{sub: QEC circuit}Quantum Error Correction Circuit}

\begin{figure*}[]
    \centering
    \includegraphics[width=\textwidth]{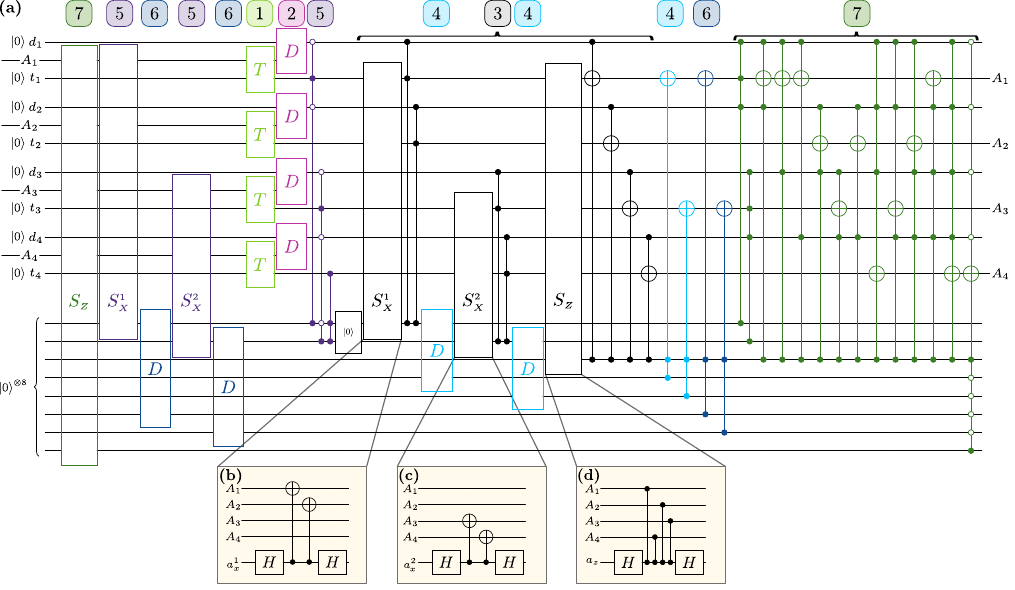}
\caption{Quantum error correction circuit. 
(a) Schematic circuit for the error-detecting and -correcting scheme. 
Operations belonging to one coherent building block are depicted in the same color.
The numbers indicate the order in which the QEC circuit is easiest to follow. 
Steps 1 and 2 correspond to erasure conversion and detection, followed by the stabilizer extraction in step 3.
Errors resulting from erased syndrome qubits during the X stabilizer extraction are detected and corrected in step 4.
To correct for erasures during the Z stabilizer extraction, additional X stabilizer extractions and corresponding coherent feedback operations are required, see step 5. 
Step 6 again ensures the fault-tolerant implementation of the additional X stabilizers.
To guarantee that the output state lies within the code space, step 7 is required.
Circuits to extract the $S_{\scriptscriptstyle X}^{\scriptscriptstyle 1}$, $S_{\scriptscriptstyle X}^{\scriptscriptstyle 2}$, and $S_{\scriptscriptstyle Z}$ stabilizers are shown in Panels (b), (c), and (d), respectively. }
    \label{fig: qec}
\end{figure*}

The measurement-free QEC circuit for detecting and correcting erasure errors using the [[4, 1, 2]] code is illustrated in Fig.~\ref{fig: qec}. 
This circuit corrects incoming correctable errors $E \in \{ e_{\scriptscriptstyle 1}, e_{\scriptscriptstyle 2}, e_{\scriptscriptstyle 3}, e_{\scriptscriptstyle 4}, Z_{\scriptscriptstyle 1}, Z_{\scriptscriptstyle 1}Z_{\scriptscriptstyle 4}, Z_{\scriptscriptstyle 3}\}$. 
Furthermore, it prevents the spread of errors such that a single erasure $e$ occurring on an arbitrary qubit during its implementation leads to the correct output state up to at most one correctable error $E$.

The basic circuit structure follows the standard steps of QEC.
In the first and second steps, erasure errors are converted and detected using transformation and detection units. 
In step 3, stabilizers are extracted to identify the type of Pauli error to which the erasures have been converted and to implement corresponding feedback. 
Finally, step 7 returns the output state to the code space.
To achieve fault-tolerance, however, these steps cannot simply be carried out one after the other: they need to be intertwined, and the additional operations of steps 4 to 6 are required.
Operations belonging to one coherent building block are depicted in the same color and labeled with the same number in Fig.~\ref{fig: qec}, where the numbering indicates the order in which the circuit is easiest to follow.    
In the following, these steps are discussed in detail.

In step 1, erasures on code block $A$ are converted into Pauli noise by four transformation units (light green). 
In step 2, detection units (purple) are implemented to detect erasures, such that the ones induced by the transformation units are caught as well.  
In step 3, stabilizers are extracted to identify whether the erasure was converted into Pauli-X or -Z errors. 
If a syndrome qubit flips and the corresponding detection unit triggers, we implement coherent feedback. 
We always read out the X stabilizers before the Z stabilizer. 
The circuits for the three stabilizer extractions are depicted in Figs.~\ref{fig: qec}(b)--(d). 
We choose this order to detect and correct erasures on syndrome qubits $a_{\scriptscriptstyle x}^{\scriptscriptstyle 1}$ and $a_{\scriptscriptstyle x}^{\scriptscriptstyle 2}$ of the X stabilizers, as they might spread to X errors on data qubits. 
Hence, two detection units that detect erased syndrome qubits are implemented.
In combination with the information from the following Z stabilizer extraction, coherent X feedback is implemented as indicated in step 4 in light blue in Fig.~\ref{fig: qec}(a).

Analogously, an erased syndrome qubit during the Z stabilizer extraction might induce Z errors on the data qubits. 
Detecting and correcting these errors would require another round of X stabilizer extraction. 
Since we cannot correct such Z errors within the same QEC circuit, we allow these errors to leave the circuit. 
The idea is to treat these errors as correctable and adapt the QEC circuit such that the next QEC round can detect and correct them.
If the CZ gates of the Z stabilizer are implemented in the order indicated in Fig.~\ref{fig: qec}(d), an erased syndrome qubit leads exactly to either a $ Z _ {\scriptscriptstyle 1} $, $Z_{\scriptscriptstyle 1}Z_{\scriptscriptstyle 4}$, or $ Z_{\scriptscriptstyle 3}$ error on the data qubits. 
These three Z errors can be separately detected by extracting the two X stabilizers at the beginning of a subsequent QEC circuit.
To correct these Z errors, we use the result from this extraction and the fact that no data qubit is erased, encoded in the detection qubits $d_{\scriptscriptstyle i}$, to apply appropriate feedback, as illustrated in step 5 in dark purple.
As we have now implemented another round of X stabilizers, we need to repeat step 4, as shown in dark blue. 

Lastly, we ensure that the output state of this QEC circuit always lies within the code space, as erasure errors remove qubits from it.
We implement feedback for two, three, or four erasures on the data qubits, shown in dark green, ensuring that the output state lies in the code space. 
This may introduce logical errors, but it allows subsequent logical operations to be performed on the code block within the code space.

This completes the construction of a QEC circuit on the [[4, 1, 2]] code able to detect and correct erasure errors $e$ and the specific group of Z errors, $ Z_{\scriptscriptstyle 1}$, $Z_{\scriptscriptstyle 1}Z_{\scriptscriptstyle 4}$, and $ Z_{\scriptscriptstyle 3}$.
Furthermore, it fulfills the requirements of fault tolerance as it does not induce more than one correctable error $E$ on the code block resulting from an erasure occurring during its implementation.

\subsection{\label{sub: Toolbox}Toolbox for Erasure Correction}
In this section, we discuss the building blocks of fault-tolerant, measurement-free detection and correction of erasure errors, which are required for implementing logical operations.
Although we work with the [[4, 1, 2]] code, these tools can be adapted to other quantum codes.
While whole building blocks are generally necessary to ensure fault tolerance, several blocks can often be simplified, adapted, or combined based on previously implemented operations and the information that can be reused. 

\underline{\textbf{Tool 0:}} detection units and transformation units form the fundamental building blocks to detect and convert erasure errors. 
Combined with the stabilizer extraction, they form the basic framework of the fault-tolerant QEC circuit. 
In most cases, it is not necessary to convert erasures when implementing logical operations. 
Thus, the basic ingredients of fault-tolerant logical gates are detection units flagging erased data qubits and the extraction of the stabilizers to identify resulting Pauli errors to apply coherent feedback. 

\underline{\textbf{Tool 1:}} As discussed above, we found that X stabilizers may induce X errors and thus require additional detection units on the syndrome qubits. 
To perform the corresponding X feedback, the Z stabilizer needs to be read out. 
Consequently, extracting the X stabilizers usually requires additional detection units on the syndrome qubits, Z stabilizer extraction on the same code block, and feedback operations conditioned on the outcomes.

\underline{\textbf{Tool 2:}} An erasure occurring on the detection qubit $d_{\scriptscriptstyle i}$ after the first CNOT gate of a detection unit may induce a Z error on data qubit $A_{\scriptscriptstyle i}$.
To correct these errors, an additional detection unit on the detection qubit $d_{\scriptscriptstyle i}$ and the extraction of corresponding X stabilizers are required. 
Based on their outcomes, the correct feedback is then applied. 

\underline{\textbf{Tool 3:}} For some logical gates, e.g., H$_{\scriptscriptstyle L}$, T$_{\scriptscriptstyle L}$, and S$_{\scriptscriptstyle L}$ gates, we need to map logical $X_{\scriptscriptstyle L}$ or $Z_{\scriptscriptstyle L}$ operators to auxiliary qubits or entangle different code blocks by applying the joint logical operators. 
To make this procedure fault-tolerant, we use an auxiliary register with two ancilla qubits initialized in the Bell state $\ket{\Phi^+}=\left(\ket{00} + \ket{11}\right)/\sqrt{2}$ for each mapping. 
This procedure prevents single erasures on ancillas from propagating to logical errors during the entanglement of different code blocks \cite{butt_2026}. 
Based on the state of the two ancilla qubits, the coherent operation can be implemented fault-tolerantly. 
We will use this tool explicitly for the state teleportation of the logical Hadamard gate, as well as for the magic state injection required for the logical S and T gates. 
The shorthand notation of mapping the logical operators $X_{\scriptscriptstyle L}^{\scriptscriptstyle A} = X_{\scriptscriptstyle 1}^{\scriptscriptstyle A}X_{\scriptscriptstyle 3}^{\scriptscriptstyle A}$ and $Z_{\scriptscriptstyle L}^{\scriptscriptstyle B} = Z_{\scriptscriptstyle 1}^{\scriptscriptstyle B}Z_{\scriptscriptstyle 2}^{\scriptscriptstyle B}$ to the auxiliary register $a$ consisting of two
ancilla qubits initialized in $\ket{0}$ is depicted in Fig.~\ref{fig: hadamard}(b) in Appendix~\ref{app: circuits}. 
In some cases, it is sufficient to use only a single ancilla qubit to extract the logical operators. 
An exemplary implementation of this reduced mapping of the logical operator $Z_{\scriptscriptstyle L}^{\text{red}} = Z_{\scriptscriptstyle 1}Z_{\scriptscriptstyle 2}$ is shown in Fig.~\ref{fig: hadamard}(c).

\underline{\textbf{Tool 4:}} To achieve fault tolerance, Tool 3 is often combined with the following construction. 
Two stabilizer-equivalent versions of a logical operator with fully disjoint support are mapped to auxiliary registers as introduced in Tool 3 \cite{butt_2026}.
In the case of the extraction of the logical $X_{\scriptscriptstyle L}$ operator, both operators $X_{\scriptscriptstyle 1}X_{\scriptscriptstyle 3}$ and $X_{\scriptscriptstyle 2}X_{\scriptscriptstyle 4}$ are successively mapped to different ancilla qubits of register $a$. 
This ensures that even if one of these mappings fails, the other succeeds, resulting in the correct state up to one correctable error.

\subsection{\label{sub: FT gates}Fault-Tolerant Logical Gates}
Panel \textbf{E.} of Fig.~\ref{fig: überblick} presents the conceptual idea of how the universal gate set $\{CNOT_{\scriptscriptstyle L}, H_{\scriptscriptstyle L}, S_{\scriptscriptstyle L}, T_{\scriptscriptstyle L}\}$ can be implemented on the [[4, 1, 2]] code. 
In this section, we design the measurement-free fault-tolerant circuits for these logical gates.

\subsubsection{\label{subsub: ft cnot} Transversal CNOT}
Although the CNOT$_{\scriptscriptstyle L}$ gate is transversal, it is not natively fault-tolerant. 
As the four physical CNOT gates entangle the two code blocks $A$ and $B$, an erasure on one of them may lead to a non-correctable Pauli error on the other. 
To make the transversal CNOT$_{\scriptscriptstyle L}$ gate fault-tolerant, we use the tools from our toolbox presented in Subsec.~\ref{sub: Toolbox}.
The measurement-free circuit for the fault-tolerant implementation of the logical CNOT$_{\scriptscriptstyle L}$ gate is shown in Fig. \ref{fig: cnot} in Appendix~\ref{app: circuits}. 

After applying the four physical CNOT gates, which entangle each pair of data qubits in the two code blocks, we use detection units (depicted in yellow) according to Tool 0 to detect erasures. 
Since erased data qubits $A_{\scriptscriptstyle i}$ may induce X errors on data qubits $B_{\scriptscriptstyle i}$, we extract the Z stabilizer of code block $B$. 
Based on the information encoded in the detection qubits of code block $A$ and the syndrome qubit of block $B$, the correct X feedback is applied.
Analogously, we detect Z errors on block $A$ resulting from erased data qubits in block $B$ by extracting the X stabilizers of code block $A$. 
To correct these errors, coherent Z feedback is applied, controlled by the detection qubits of code block $B$ and the syndrome qubits of code block $A$. 

We use Tool 1 to mitigate the effects of erased syndrome qubits.
We implement detection units on the syndrome qubits and a Z stabilizer extraction to apply the required X feedback, shown in pastel orange. 

To prevent erasures on detection qubits from spreading to Z errors on the data qubits, detection units on the detection qubits of the detection units acting on the data qubits are required according to Tool 2. 
Based on the X stabilizer extractions of both code blocks, coherent feedback is applied as shown in brown.

\subsubsection{\label{subsub: Hadamard} Hadamard with State Teleportation}
We use a protocol based on state teleportation to implement the logical Hadamard gate. 
The gates required for the logical implementation are depicted in black in Fig.~\ref{fig: hadamard}(a) in Appendix~\ref{app: circuits}, which shows the circuit on a high level. 
To make it fault-tolerant, we add the colored operations.

First, we fault-tolerantly prepare code block $B$ in the logical state $\ket{+_{\scriptscriptstyle L}}$ with the fault-tolerant protocol presented in Subsec.~\ref{sub: FT encode}. 
Code block $A$ encodes the logical state $\ket{\Psi_{\scriptscriptstyle L}}$ to which we want to apply the Hadamard gate. 

To fault-tolerantly teleport the state from code block $A$ to code block $B$, the auxiliary register $a$ is prepared in the Bell state $\ket{\Phi^+} = \left(\ket{00} + \ket{11} \right)/\sqrt{2}$, and two equivalent representations with fully disjoint support of the logical operators $X_{\scriptscriptstyle L}^{\scriptscriptstyle A}$ and $Z_{\scriptscriptstyle L}^{\scriptscriptstyle B}$ are mapped to register $a$, see Fig.~\ref{fig: hadamard}(b).
Coherent X feedback based on the state of register $a$ is applied to code block $B$ after each mapping. 
Next, the logical operator $Z_{\scriptscriptstyle L}^{\scriptscriptstyle A}$ is read out, and the corresponding coherent X feedback is applied to code block $B$.
For this extraction, Tool 4 is sufficient to ensure fault tolerance, such that the auxiliary register $a$ reduces to a single qubit, see Fig.~\ref{fig: hadamard}(c).

To detect erasures on block $A$, we apply Tool 0 by implementing detection units and extracting the X and Z stabilizers as shown in pink and orange, respectively. 
To detect erasures on register $a$, another set of detection units depicted in yellow is applied. 
Based on the stabilizer extractions, coherent feedback is applied to block $A$ if erasures were detected on register $a$, as indicated by the blue box in Fig.~\ref{fig: hadamard}(d). 
To catch errors resulting from erased syndrome qubits, we use Tool 1 and implement detection units after X stabilizer extractions to apply corresponding feedback. 

Since the output state of the logical Hadamard gate is encoded in block $B$, feedback is required in this code block as well. 
First, a full stabilizer extraction, depicted in orange, is implemented on code block $B$. Afterwards, based on the results and the state of the detection qubits of the register $a$, coherent feedback is applied to code block $B$, see the second blue box in Fig.~\ref{fig: hadamard}(d). 

To prevent $ Z_{\scriptscriptstyle 1}$, $Z_{\scriptscriptstyle 1}Z_{\scriptscriptstyle 4}$, and $ Z_{\scriptscriptstyle 3}$ errors from spreading and accumulating, we detect them via X stabilizer extraction and detection units as shown in Fig.~\ref{fig: hadamard}(e). 
Coherent feedback operations controlled by the syndrome and detection qubits are then implemented. 
Following Tool 2, we implement additional detection units on the detection qubits and extract a second round of X stabilizers to detect and correct Z errors. 
According to Tool 1, we implement another set of detection units on the syndrome qubits. 
Corresponding X feedback is then applied in box 2 in Fig.~\ref{fig: hadamard}(f) after a Z stabilizer extraction of block $A$. 

To guarantee that erasures and resulting Pauli errors do not spread from the first part of the state teleportation into the second part, we apply the gray box 2 as shown in Fig.~\ref{fig: hadamard}(f). 
If data qubit $A_{\scriptscriptstyle 1}$ or $A_{\scriptscriptstyle 3}$ is erased during the first part, the read-out of operator $X_{\scriptscriptstyle L}$ might lead to an error on the auxiliary register that potentially spreads an X error onto code block $B$.
Hence, we implement detection units on block $A$ and extract the Z stabilizer of block $B$ in order to implement the corresponding X feedback.

\subsubsection{\label{subsub: S gate}S Gate with Magic State Injection}
We implement a measurement-free fault-tolerant logical S gate using magic state injection as shown in Fig.~\ref{fig: s gate} in Appendix~\ref{app: circuits}. 
First, we prepare code block $B$ in the magic S state $\ket{M_{\scriptscriptstyle S}} = \left(\ket{0_{\scriptscriptstyle L}} + e^{i\frac{\pi}{2}}\ket{1_{\scriptscriptstyle L}
}\right)/\sqrt{2}$ using the protocol presented in Subsec.~\ref{sub: FT encode} to inject its phase to the logical state $\ket{\Psi_{\scriptscriptstyle L}}$ encoded in block $A$. 

Secondly, code blocks $A$ and $B$ are entangled via the logical CNOT gate introduced in Subsubsec.~\ref{subsub: ft cnot}.
Similar to the logical Hadamard gate, we use Tools 3 and 4, and prepare an auxiliary register $a$ in the Bell state $\ket{\Phi^+}$. 
Next, we  successively map two representations with disjoint support of the logical operator $Z_{\scriptscriptstyle L}^{\scriptscriptstyle B}$ to register $a$. 
Each of the two ancilla qubits then controls a physical CZ gate, forming the coherent feedback on code block $A$. 

To detect erasures on block $B$ and correct resulting Pauli errors on block $A$, we follow Tool 0 by implementing detection units on the data qubits of code block $B$, shown in pink.
For the magic state injection, only CZ gates are required, such that erasures can induce only Z errors. 
Hence, we extract X stabilizers on both code blocks as indicated in orange.  
Based on the syndrome and detection qubits, Z feedback is applied to code block $B$ as shown in pink.

Since the X stabilizer extraction on code block $A$ might induce X errors, we use Tool 1 and add detection units on the syndrome qubit and extract the Z stabilizer of block $A$. 
The syndrome and detection qubits then control the corresponding X feedback operation. 

Erasures in register $a$ might spread Z errors onto code block $A$, such that we need to implement another set of detection units on the ancilla qubits in register $a$, as shown in yellow in Fig.~\ref{fig: s gate}. 
Combining the erasure information with the one from the X syndrome extraction, coherent Z feedback is implemented, as depicted in yellow.

\subsubsection{\label{subsub: T gate}T Gate with Magic State Injection}
The final gate to complete the universal gate set is the T gate, which is constructed via magic state injection in a manner similar to the S gate.
The fault-tolerant circuit is shown in Fig.~\ref{fig: T gate} in Appendix~\ref{app: circuits}.
The gates required for the logical implementation of the magic state injection on the [[4, 1, 2]] code are shown in black in Fig.~\ref{fig: T gate}(a). 

Code block $A$ encodes the input state $\ket{\Psi_{\scriptscriptstyle L}}$ to which the T gate will be applied. 
Using the fault-tolerant encoding presented in Subsec.~\ref{sub: FT encode}, code blocks $B$ and $C$ are prepared in the magic T state $\ket{M_{\scriptscriptstyle T}} = \left(\ket{0_{\scriptscriptstyle L}} + e^{i\frac{\pi}{4}}\ket{1_{\scriptscriptstyle L}
}\right)/\sqrt{2}$ and the magic S state $\ket{M_{\scriptscriptstyle S}} = \left(\ket{0_{\scriptscriptstyle L}} + e^{i\frac{\pi}{2}}\ket{1_{\scriptscriptstyle L}}\right)/\sqrt{2}$, respectively.
Code blocks $A$ and $B$ are then entangled via the fault-tolerant logical CNOT$_{\scriptscriptstyle L}$ gate introduced in Subsubsec.~\ref{subsub: ft cnot}. 

Next, a logical CCNOT-like operation flipping logical qubit $C$ controlled by logical qubits $A$ and $B$ would be required, as illustrated in Panel \textbf{E.} of Fig.~\ref{fig: überblick}. 
Since code blocks $B$ and $C$ are discarded  after the magic state injection, coherent feedback can be realized by first mapping the logical operator $Z_{\scriptscriptstyle L}^{\scriptscriptstyle B}$ onto an auxiliary register $a$. 
Using Tools 3 and 4, two versions of the logical operator are subsequently mapped to a Bell pair of ancilla qubits initialized in $\ket{\Phi^+}$. 
Afterwards, the CCNOT-like feedback is implemented via four physical CCNOT gates acting on code block $C$ controlled by logical qubit $A$ and the ancilla qubits of auxiliary register $a$. 

Next, Z feedback on code block $A$, controlled by the states of blocks $B$ and $C$, is needed.
To achieve this, we map the logical operators $Z_{\scriptscriptstyle L}^{\scriptscriptstyle B}$ and $Z_{\scriptscriptstyle L}^{\scriptscriptstyle C}$ to register $a$, which then controls the Z feedback acting on code block $A$. 

Now, we implement the operations required to detect erasures and correct the resulting errors, which are shown in different colors in Fig.~\ref{fig: T gate}.
Boxes 1 and 2, see Figs.~\ref{fig: T gate}(d) and (e), are required to prevent the spread and accumulation of errors across the circuit and will be explained in more detail below. 

We implement detection units, depicted in yellow, on register $a$ to prevent erased ancilla qubits from spreading errors onto the logical qubits. 
To detect the Pauli-X errors to which erasures in register $a$ have been converted, we extract the Z stabilizer of code block $B$ and apply corresponding X feedback as shown in yellow in Fig.~\ref{fig: T gate}(b).

Analogously, erased ancilla qubits in the second part of the circuit may spread to Z errors on code block $A$. 
We detect them with X stabilizer extractions and apply corresponding feedback, indicated in Fig.~\ref{fig: T gate}(c).
Following Tool 1, we additionally detect erasures on the syndrome qubit and correct resulting X errors by extracting the Z stabilizer of code block $A$.

Achieving full fault tolerance requires additional operations between the different parts of the circuit, which are implemented in boxes 1 and 2.
As we map four representations of the logical $Z_{\scriptscriptstyle L}^{\scriptscriptstyle B}$ operator to the auxiliary register, we need to perform erasure-detecting and -correcting steps in between, which are represented by box 1 and shown in more detail in Fig.~\ref{fig: T gate}(d). 
Similar to the QEC circuit constructed in Subsec.~\ref{sub: QEC circuit}, we convert erasures on the data qubits of code block $B$ with transformation units to Pauli errors and use Tool 0 to correct the resulting X errors based on information from subsequent detection units and a Z stabilizer extraction as shown in purple in Fig.~\ref{fig: T gate}(d).
The feedback of the X errors on code block $C$ is controlled by the syndrome qubit of the already extracted Z stabilizer and is included in box 2, illustrated in Fig.~\ref{fig: T gate}(e). 

Since the CCNOT gates entangle logical qubits $A$, $B$, and $C$, erasures on $A$ and $B$ may spread to X errors on $C$ and must be corrected before the second part of the magic state injection. 
Hence, we implement detection units on blocks $A$ and $B$ to control X feedback operations on block $C$, as indicated in pink in Fig.~\ref{fig: T gate}(e). 
According to Tool 2, detection units might induce errors themselves, and hence, we implement additional detection units on the detection qubits. 
Furthermore, we implement a detection unit to detect erasures on code block $C$ and correct the resulting X errors on code block $A$.
Lastly, all still pending feedback operations correcting remaining Z errors on code block $A$ are collected in box 3 at the end of the circuit and shown in Fig.~\ref{fig: T gate}(f).

\section{\label{sec: noise model}Logical Noise Model}
\begin{figure*}[]
    \centering
    \includegraphics[width=\textwidth]{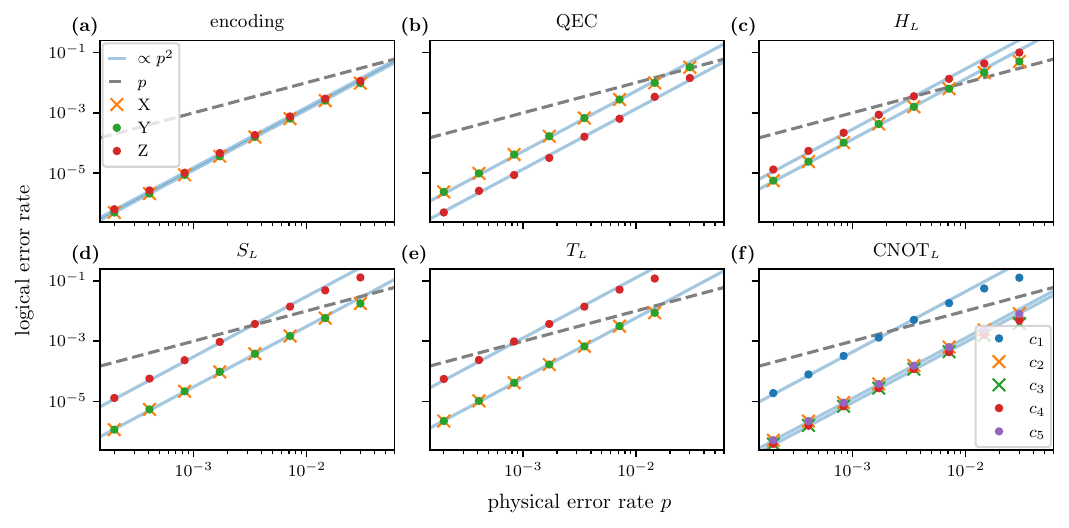}
\caption{ Characterization of the logical noise model for (a) the encoding circuit, (b) the QEC circuit, (c) the logical Hadamard gate, (d) the logical S$_{\scriptscriptstyle L}$ gate, (e) the logical T$_{\scriptscriptstyle L}$ gate, and (f) the logical CNOT$_{\scriptscriptstyle{L}}$ gate.  
The single-qubit operations ((a)--(e)) give rise to Pauli-X, -Y, and -Z errors, while the Kraus channel of the CNOT$_{\scriptscriptstyle{L}}$ gate can be approximated by the identity operator and five Kraus operators. 
The numerical rates for the three logical X$_{\scriptscriptstyle L}$, Y$_{\scriptscriptstyle L}$, and Z$_{\scriptscriptstyle L}$ Pauli errors and the five Kraus operators were determined with standard quantum process tomography and are represented as points.
The light blue lines correspond to quadratic fit functions $\propto p^2$.
The gray dashed line represents the physical error rate $p$ and indicates the break-even points $p_{\scriptscriptstyle \text{be}}$ at the intersections with the error rates.  }
    \label{fig: noise model}
\end{figure*}
Here, we present the characterization of the logical noise model of the designed circuits. 
To identify the effective logical errors on the logical qubits, we simulate faulty circuits with randomly placed erasures. 
We perform standard quantum process tomography (SQPT) with the ideal logical $n$-qubit input states $\{\ket{0_{\scriptscriptstyle L}}, \ket{1_{\scriptscriptstyle L}}, \ket{+_{\scriptscriptstyle L}}, \ket{i+_{\scriptscriptstyle L}}=\left(\ket{0_{\scriptscriptstyle L}} + i\ket{1_{\scriptscriptstyle L}}\right)/\sqrt{2}\}^{\otimes n}$.
We compare the output state obtained from 50,000 shots of the numerical simulation with the ideal output state resulting from the logical operation. 
From that, we extract the Kraus channel characterizing the noisy logical operation. 

For the logical single-qubit operations, the logical noise model can be characterized by a single-qubit Pauli channel 
\begin{equation}
    \label{eq: pauli channel }
    \mathcal{E}_{\scriptscriptstyle \text{Pauli}}(\rho) = p_{\scriptscriptstyle I}\mathbbm{1}\rho\mathbbm{1} + p_{\scriptscriptstyle x}X\rho X + p_{\scriptscriptstyle y}Y\rho Y + p_{\scriptscriptstyle z}Z\rho Z
\end{equation}
with $p_{\scriptscriptstyle I} = 1 - (p_{\scriptscriptstyle x} + p_{\scriptscriptstyle y} + p_{\scriptscriptstyle z})$.
Hence, the logical errors corrupting the output state are the logical Pauli-X, -Y, and -Z errors. 
The corresponding rates of these errors for the encoding, the QEC circuit, the Hadamard gate, the S$_{\scriptscriptstyle L}$, and the T$_{\scriptscriptstyle L}$ gates  are shown in Figs.~\ref{fig: noise model}(a)--(e).

As the CNOT$_{\scriptscriptstyle L}$ gate operates on two logical qubits, erasures in one code block may lead to errors on the other, such that errors on the two-qubit output state are most likely correlated.
Consequently, the logical noise model of the CNOT$_{\scriptscriptstyle L}$ gate cannot be described by a general two-qubit Pauli noise channel.
Analyzing the dominant errors, we identify the identity operator and the five most relevant Kraus operators 
\begin{equation}
    \label{eq: cnot kraus ops}
    \begin{split}
    K_{\scriptscriptstyle I} &= \sqrt{p_{\scriptscriptstyle I}}\mathbbm{1}\mathbbm{1}, ~~
    K_{\scriptscriptstyle1} = \sqrt{c_{\scriptscriptstyle 1}}\left(\mathbbm{1}\mathbbm{1} + XX +YY + ZZ \right),\\
    K_{\scriptscriptstyle2} &= \sqrt{c_{\scriptscriptstyle 2}}\left( \mathbbm{1}X + X\mathbbm{1} \right), ~~
    K_{\scriptscriptstyle3} = \sqrt{c_{\scriptscriptstyle 3}}\left(\mathbbm{1}Z + Z\mathbbm{1}\right),\\ 
    K_{\scriptscriptstyle4} &= \sqrt{c_{\scriptscriptstyle 4}}\left(XY - YX \right), ~~
    K_{\scriptscriptstyle5} = \sqrt{c_{\scriptscriptstyle 5}}\left(YZ - ZY\right)
    \end{split}
\end{equation}
approximating the logical noise model of the CNOT$_{\scriptscriptstyle L}$ gate.
Here, the identity matrix for one qubit is described by $\mathbbm{1}$, while $X$, $Y$, and $Z$ are the single-qubit Pauli operators.
The final errors in the two logical code blocks encoding the logical output states are complex combinations of correlated Pauli errors in each code block. 
The numerically determined rates of the Kraus operators are shown in Fig.~\ref{fig: noise model}(f). 
The most dominant contribution to the final logical error of the CNOT$_{\scriptscriptstyle L}$ gate is characterized by the Kraus operator $K_{\scriptscriptstyle 1}$. 
In Appendix~\ref{app: cnot}, we explain how we numerically derived these error rates. 

To verify that the noise channels correctly describe the logical noise model of the circuits, we conduct a consistency check. 
For that purpose, the code blocks of the $n$-qubit operation are initialized in the arbitrary logical state $\ket{\Psi_{\scriptscriptstyle L}} = \left[\left(\ket{0_{\scriptscriptstyle L}} + e^{i\pi/7}\ket{1_{\scriptscriptstyle L}}\right)/\sqrt{2}\right]^{\otimes n}$ that is sensitive to the Pauli-X, -Y, and -Z errors.  
Then, the logical error rate for that input state is determined numerically. 
To confirm that the determined noise channels reproduce these results, the infidelity $1-\mathcal{F}$ between the input state $\ket{\Psi_{\scriptscriptstyle L}}\bra{\Psi_{\scriptscriptstyle L}}$ and the output of the Kraus channel $\mathcal{E}(\ket{\Psi_{\scriptscriptstyle L}}\bra{\Psi_{\scriptscriptstyle L}})$ is calculated. 
We verify for all six logical operations that the results lie within the error bars expected for simulations with 50,000 shots. 

The break-even points, below which the logical errors become less probable than physical errors, are given by the intersection of the fit functions $\propto p^2$ shown in blue with the physical error rate $p$ represented by the gray dashed line. 
We find promisingly high break-even points $> 10^{-2}$ for the encoding and the QEC circuit. 
As the circuits of the logical gates are significantly larger, containing more two- and multi-qubit gates as well as qubits, the corresponding break-even points are lower, as is to be expected. 
For the CNOT$_{\scriptscriptstyle L}$, the Hadamard, and the S$_{\scriptscriptstyle L}$ gates the break-even points still clearly lie above $10^{-3}$. 
For the logical T gate, which requires more than 30 qubits and over 300 two- and three-qubit gates, the break-even point is of the order of $10^{-3}$.

\section{Conclusion and Outlook}
\label{sec: conclusion}

In this work, we have analyzed the measurement-free quantum error correction of erasure errors.
In particular, we have constructed a fault-tolerant circuit to detect and correct erasure errors, an encoding protocol to prepare an arbitrary logical state fault-tolerantly, and the fault-tolerant universal gate set $\{{CNOT_{\scriptscriptstyle L}, H_{\scriptscriptstyle L}, S_{\scriptscriptstyle L}, T_{\scriptscriptstyle L}}\}$.
We encode the logical qubits in the [[4, 1, 2]] erasure-correcting quantum code.
On this code, the logical CNOT$_{\scriptscriptstyle L}$ gate is the only transversal gate of the universal gate set. 
Hence, we implemented the logical Hadamard gate via state teleportation and the logical S$_{\scriptscriptstyle L}$ and T$_{\scriptscriptstyle L}$ gates via magic state injection.
Furthermore, we have presented a toolbox for detecting and correcting erasure errors, avoiding mid-circuit measurements.
Although we specifically worked with the [[4, 1, 2]] code, we expect that our proposed protocols and the toolbox extend to other quantum codes to correct erasure errors and achieve fault tolerance.
Furthermore, we have analyzed the logical noise model of all presented circuits. 
We found that general Pauli noise channels can characterize the noise of single-qubit operations. 
Since the CNOT$_{\scriptscriptstyle L}$ gate is an entangling gate, its noise model is more complex. 
We have developed a strategy to extract the most dominant Kraus operators approximating the noise channel.
The break-even points are found to fall in a regime of experimentally relevant error rates of neutral-atom experiments \cite{bluvstein_2026, evered_2026}. 

This work offers a starting point for correcting erasure errors while simultaneously avoiding challenging and costly mid-circuit measurements.
This could be beneficial for different quantum computing platforms, such as Rydberg platforms. 
A key feature of our scheme is that erasures only occur on the physical level.
Since the QEC circuit always returns the encoded state to the code space, the logical qubits of the [[4, 1, 2]] code are erasure-free and are corrupted only by logical Pauli errors with suppressed logical error rates. 
Therefore, they are well-suited as the lowest level of a concatenated architecture. 
On higher levels, the remaining Pauli errors can be corrected by conventional quantum error correction schemes, such as surface or color codes, in either a measurement-free or measurement-based scheme. 

Our work thus serves as a proof of principle that measurement-free QEC of erasure errors is feasible.
In practice, however, erasures are expected to occur alongside computational errors. 
When computational errors occur at sufficiently low rates, our framework is still valid.
The computational errors can be corrected on the next level of concatenation. 
For larger computational error rates, our approach can be straightforwardly extended to other quantum codes capable of correcting erasures and computational errors simultaneously.

\section*{Acknowledgments}
\label{sec: acknowledgments}
We acknowledge funding from the Federal Ministry of Research, Technology and Space (BMFTR) under the grant MUNIQC-Atoms and from the Deutsche Forschungsgemeinschaft (DFG) under the Priority Programme SPP 2514.
M.M. furthermore acknowledges funding from the Deutsche Forschungsgemeinschaft (DFG, German Research Foundation) through Germany’s Excellence Strategy through the Cluster of Excellence Matter and Light for Quantum Computing (ML4Q), EXC 2004/2, Project No. 390534769. 

\section*{Data Availability}
The Qiskit code implementing the circuits presented in this paper is openly available at \cite{DARUS-6887_2026}.

\appendix

\section{Resources}

Tab.~\ref{tab: resources} lists the number of CZ, CCZ, and CCCZ gates as well as the number of qubits required for the circuits of the encoding, the QEC circuit, and the logical universal gate set $\{CNOT_{\scriptscriptstyle L},~H_{\scriptscriptstyle L}, ~S_{\scriptscriptstyle L}, ~ T_{\scriptscriptstyle L}\}$.

\begin{table}[h]
  \caption{Number of two- and multi-qubit gates as well as qubits required for the different circuits. }
  \label{tab: resources}
\begin{ruledtabular}
\begin{tabular}{lcccc}
\textrm{circuit}&
\textrm{CZ}&
\textrm{CCZ}&
\textrm{CCCZ}&
\textrm{qubits}\\
\colrule
encoding & 16 & 13 & 0 & 9\\
QEC & 44 & 19 & 20 & 17 \\
CNOT$_{\scriptscriptstyle L}$ & 50 & 15 & 0 & 15 \\
H$_{\scriptscriptstyle L}$ & 114 & 46 & 2 & 21 \\
S$_{\scriptscriptstyle L}$ & 96 & 35 & 0 & 15 \\
T$_{\scriptscriptstyle L}$ & 210 & 93 & 0 & 36  \\
\end{tabular}
\end{ruledtabular}
\end{table}

\section{Circuits}
\label{app: circuits}
In this section, we present explicit fault-tolerant circuits that implement the presented logical operations on the [[4, 1, 2]] code. 
The circuits shown are intended to prioritize readability over resource optimization.
For the numerical simulations, we reduce the number of required qubits by resetting and reusing ancilla qubits wherever possible.

\begin{figure}[]
    \centering
    \includegraphics[width=\columnwidth]{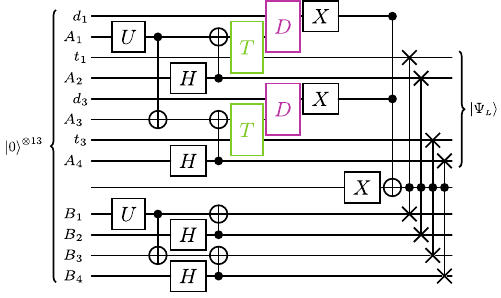}
\caption{ Detailed circuit for the fault-tolerant encoding of an arbitrary logical state.
Two code blocks are prepared in the desired state  described by the unitary rotation $U$. 
Transformation units and detection units on code block $A$ detect problematic erasures. 
If an erasure is detected, conditioned SWAP gates are triggered, swapping the non-corrupted state of the second code block onto block $A$. }
    \label{fig: encoder}
\end{figure}

Fig.~\ref{fig: encoder} shows the circuit for encoding an arbitrary logical state. 

\begin{figure*}[]
    \centering
    \includegraphics[width=\textwidth]{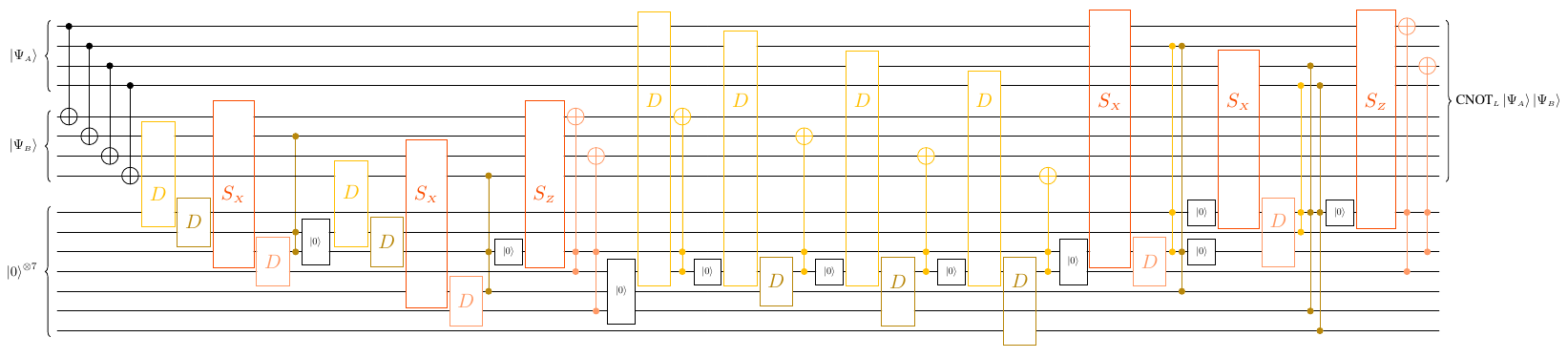}
\caption{Detailed circuit for the fault-tolerant logical CNOT$_{\scriptscriptstyle L}$ gate. 
Although the CNOT$_{\scriptscriptstyle L}$ gate is transversal, it requires erasure-detecting and -correcting schemes to provide fault tolerance. 
As erasures on one code block spread to Pauli errors on the other, we detect erased data qubits in code blocks $A$ and $B$ with detection units depicted in yellow. 
To detect the resulting Pauli error in the other code block, the stabilizers are extracted as shown in orange. 
The information is then combined to implement corresponding feedback without any measurements. 
To detect erasures on detection and syndrome qubits, detection units depicted in brown and pastel orange are additionally implemented, and corresponding feedback operations are applied. } 
    \label{fig: cnot}
\end{figure*}

In the following circuits, we use different colors to indicate which operations belong together or to a specific group. 
In Fig.~\ref{fig: cnot}, we present the fault-tolerant CNOT$_{\scriptscriptstyle L}$ gate. 
Stabilizer extractions are shown in orange, while detection units detecting erasures on data qubits are shown in yellow. 
The detection units acting on detection qubits of the yellow detection units are presented in brown, and detection units acting on the syndrome qubits of the X stabilizer extractions are presented in pastel orange. 
The feedback operations are depicted in the same color as the corresponding DU. 

\begin{figure*}[]
    \centering
    \includegraphics[width=\textwidth]{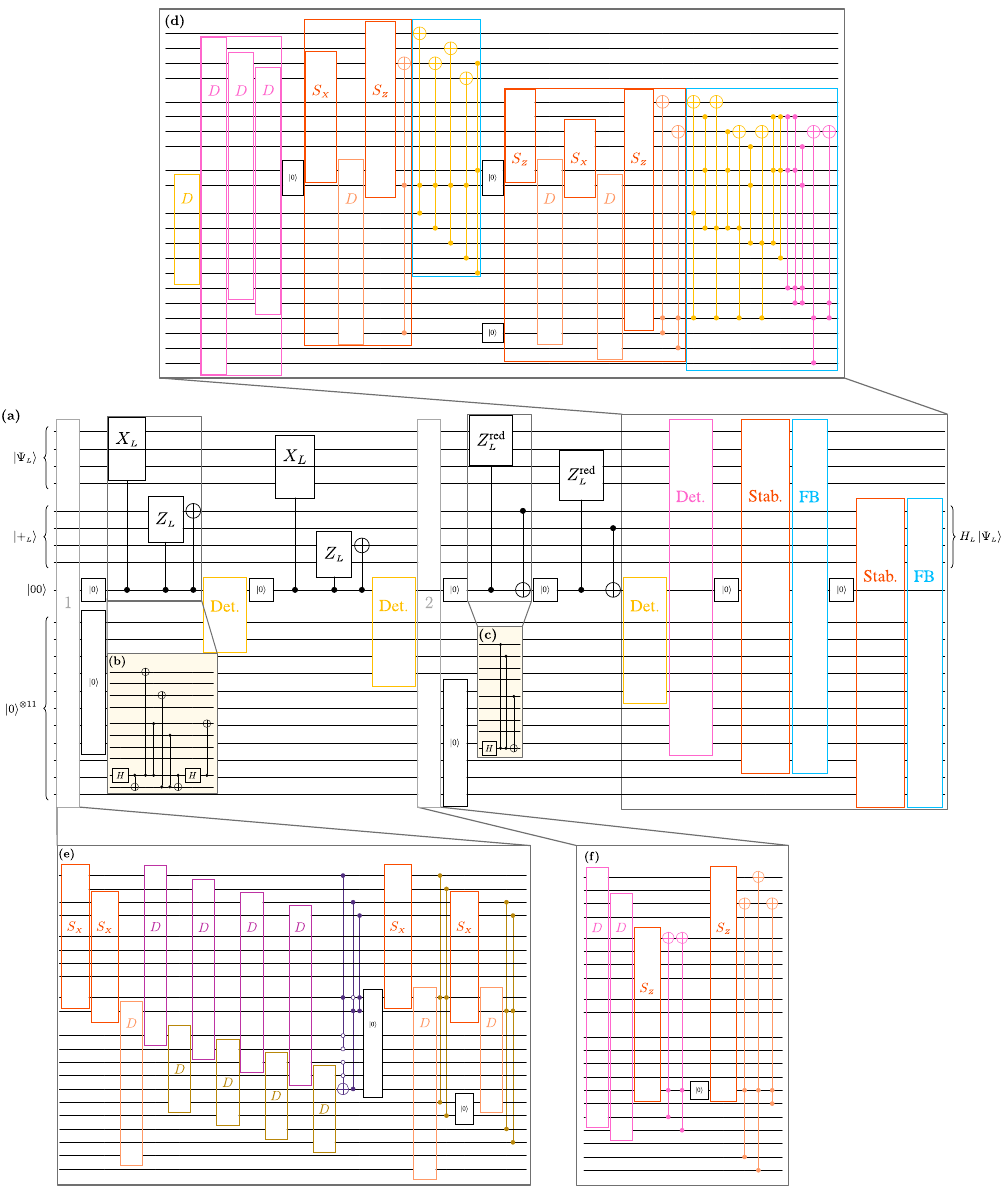}
\caption{Detailed circuit for the fault-tolerant Hadamard gate.
(a) The logical state of code block $A$ is teleported to code block $B$ initialized in the logical state $\ket{+_{\scriptscriptstyle L}}$, see black operations. 
The detailed implementation of mapping the logical operators to the auxiliary register is shown in (b) and (c). 
To ensure fault tolerance, detection units flagging erasures on ancillas (yellow) and data qubits (pink) are implemented. 
Combined with stabilizer extractions (orange), measurement-free feedback is implemented (light blue). 
For detailed implementation, see (d). 
To intercept error spread and accumulation, additional operations, represented as boxes 1 and 2, are needed. 
Their concrete implementations are shown in (e) and (f).
}
    \label{fig: hadamard}
\end{figure*}

Fig.~\ref{fig: hadamard} illustrates the different parts of the circuit encoding a fault-tolerant logical Hadamard gate. 
To implement this gate, we utilize state teleportation. 
Fig.~\ref{fig: hadamard}(a) presents the circuit on a high level, while Figs.~\ref{fig: hadamard}(b) and (c) show the mapping of the logical operators to the auxiliary register in detail. 
Fig.~\ref{fig: hadamard}(d) shows how the circuit can be made fault-tolerant. 
The operations shown in Figs.~\ref{fig: hadamard}(e) and (f) are required to detect and correct incoming errors and to prevent error propagation and accumulation across the circuit. 

\begin{figure*}[]
    \centering
    \includegraphics[width=\textwidth]{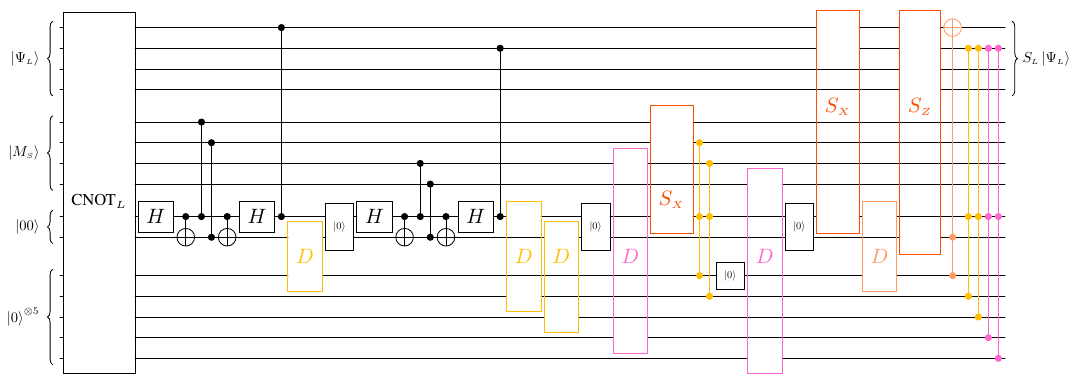}
\caption{Detailed circuit for the fault-tolerant S gate.
The phase of the magic S state $\ket{M_{\scriptscriptstyle S}}$, in which code block $B$ is prepared, is injected onto code block $A$, see black operations. 
After entangling code blocks $A$ and $B$ via a logical CNOT$_{\scriptscriptstyle L}$ gate, the logical operator $Z_{\scriptscriptstyle L}^{\scriptscriptstyle B}$ is mapped to the auxiliary register. 
Based on the outcome, coherent feedback is applied to code block $A$ to inject the desired phase.
To make this procedure fault-tolerant, detection units flagging erasures on code block $B$ (pink) and the auxiliary register $a$ (yellow) are implemented. 
Additionally, stabilizers of both code blocks are extracted (orange), such that feedback can be applied accordingly. }
    \label{fig: s gate}
\end{figure*}

The circuit of the logical S$_{\scriptscriptstyle L}$ gate is depicted in Fig.~\ref{fig: s gate}. 
We implement this gate via magic state injection, see black gates. 
The colored operations are required for the fault-tolerant implementation. 

\begin{figure*}[]
    \centering
    \includegraphics[width=\textwidth]{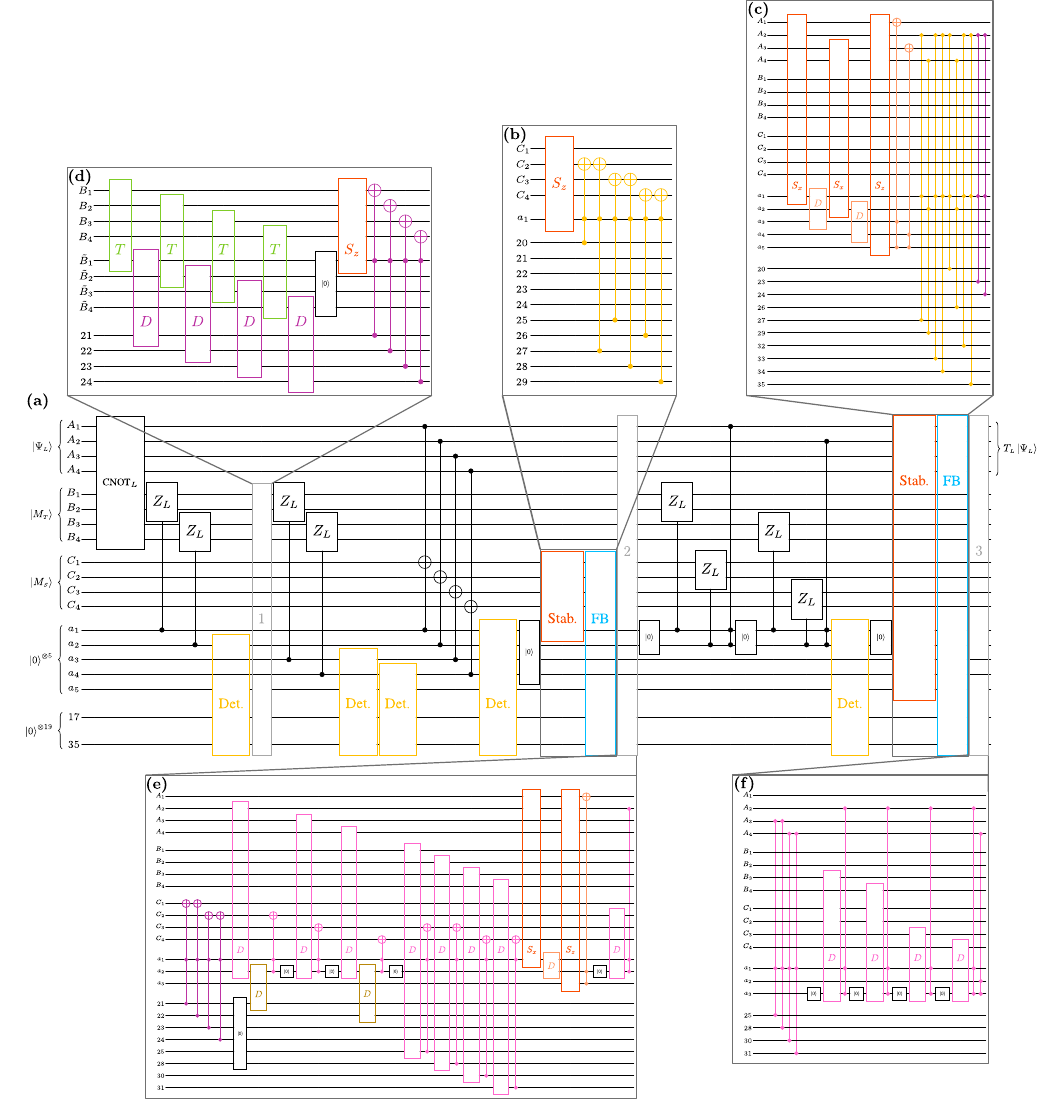}
\caption{Detailed circuit for the fault-tolerant T gate.
(a) We use magic state injection and thus prepare code blocks $B$ and $C$ in the magic T state $\ket{M_{\scriptscriptstyle T}}$ and the magic S state $\ket{M_{\scriptscriptstyle S}}$, respectively. 
After entangling blocks $A$ and $B$ via the logical CNOT$_{\scriptscriptstyle L}$ gate, the logical operator $Z_{\scriptscriptstyle L}^{\scriptscriptstyle B}$ is mapped to the auxiliary register to apply coherent X feedback to block $C$. 
Next, Z feedback is applied to block $A$ after mapping the operators $Z_{\scriptscriptstyle L}^{\scriptscriptstyle B}Z_{\scriptscriptstyle L}^{\scriptscriptstyle C}$ to the auxiliary register. 
To achieve fault tolerance, erasures on ancilla qubits are detected with detection units (yellow), stabilizers are extracted (orange), and measurement-free feedback is applied (light blue). 
Detailed implementations are shown in (b) and (c). 
To intercept error spread and accumulation, additional operations, represented as boxes 1 and 2, are needed. 
Their concrete implementations are shown in (d) and (e).
Box 3, shown in detail in (f), contains all still pending feedback operations to correct Z errors on code block $A$.
}
    \label{fig: T gate}
\end{figure*}

The fault-tolerant implementation of the logical T$_{\scriptscriptstyle L}$ gate is illustrated in Fig.~\ref{fig: T gate}.
We use magic state injection to inject the desired phase, and depict the circuit on a high level in Fig.~\ref{fig: T gate}(a).
The detailed implementation of the stabilizer extractions and the feedback operations are shown in Figs.~\ref{fig: T gate}(b) and (c).
To intercept error spread and accumulation, we require the additional operations from Figs.~\ref{fig: T gate}(d) and (e). 
The detailed implementation of the still pending feedback operations is shown in Fig.~\ref{fig: T gate}(f).

\section{Derivation of the noise channel for the CNOT gate}
\label{app: cnot}
Since the CNOT$_{\scriptscriptstyle L}$ gate acts on two logical qubits, erasures on one code block may lead to errors on the other block. 
Consequently, the errors on the output states of the logical qubits are most likely correlated, and a general Pauli noise channel cannot describe the logical noise model.
For a fixed  basis $\{E_{\scriptscriptstyle k}\}$ of the operator space, the Kraus operators are given by
\begin{equation}
    \label{eq: Kraus ops}
    K_{\scriptscriptstyle k} = \sum_{\scriptscriptstyle m} c_{\scriptscriptstyle km} E_{\scriptscriptstyle m}
\end{equation}
with the complex coefficients $c_{\scriptscriptstyle km}$.
The full noise channel then has the form 
\begin{equation}
    \label{eq: Kraus channel}
    \mathcal{E}(\rho) = \sum_{\scriptscriptstyle m, n}  E_{\scriptscriptstyle m} \rho E_{\scriptscriptstyle n}^\dagger \chi_{\scriptscriptstyle mn}
\end{equation}
with the entries
\begin{equation}
    \label{eq: chi matrix entries}
    \chi_{\scriptscriptstyle mn} = \sum_{\scriptscriptstyle k}c_{\scriptscriptstyle km}c_{\scriptscriptstyle kn}^*
\end{equation} 
of the Chi matrix $\chi$.

To find a set of Kraus operators $K_{\scriptscriptstyle k}$ approximating the full noise channel of the form $\mathcal{E}(\rho) = \mathcal{E}_{\scriptscriptstyle \text{app}}(\rho) + \Delta\mathcal{E}(\rho)$, we again perform SQPT and numerically determine the Chi matrix $\chi$. 
The entries with the largest weights indicate the most relevant errors and suggest the structure of the dominant Kraus operators.
We assume that we can truncate the full noise channel $\mathcal{E}(\rho)$ after the $m$ most dominant operators $E_{\scriptscriptstyle k}$, such that it can be approximated by
\begin{equation}
    \label{eq: approx kraus channel}
    \mathcal{E}_{\scriptscriptstyle \text{app}}(\rho) = p_{\scriptscriptstyle I}\mathbbm{1}\rho\mathbbm{1} + \sum_{k = 1}^{m} c_{\scriptscriptstyle k} E_{\scriptscriptstyle k}\rho E_{\scriptscriptstyle k}^\dagger.
\end{equation}
Let $\chi_{\scriptscriptstyle \text{app}}$ characterize the approximated Kraus channel $\mathcal{E}_{\scriptscriptstyle \text{app}}(\rho)$, while $\Delta\chi$ describes the remaining part $\Delta\mathcal{E}(\rho)$.
For Eq. \eqref{eq: approx kraus channel} to be a consistent approximation of the Kraus channel, $\mathcal{E}_{\scriptscriptstyle \text{app}}(\rho)$ and $\Delta \mathcal{E}(\rho)$ as well as $\chi_{\scriptscriptstyle \text{app}}$ and $\Delta \chi$ must meet certain requirements.
\begin{enumerate}
    \item  $\mathcal{E}_{\scriptscriptstyle \text{app}}(\rho)$ should describe a proper Kraus channel with Kraus operators as in Eq. \eqref{eq: Kraus ops} fulfilling the completeness relation $ \sum_{\scriptscriptstyle k}  K_{\scriptscriptstyle k}^\dagger K_{\scriptscriptstyle k} = \mathbbm{1}$.
    
    \item Consequently, $\Delta\mathcal{E}(\rho)$ needs to define a proper Kraus channel as well and $\Delta\chi$ needs to be positive semidefinite. 
    
    \item The contribution of $\Delta\mathcal{E}(\rho)$ must be sufficiently small, such that $\Delta\chi \ll \chi_{\scriptscriptstyle \text{app}}$ holds.
\end{enumerate}
To fulfill these conditions, we seek a decomposition of the form of Eq. \eqref{eq: approx kraus channel}, while maximizing the coefficients $p_{\scriptscriptstyle I}, c_{\scriptscriptstyle k} \ge 0$ such that the remaining part $\Delta\mathcal{E}(\rho)$ is still positive semidefinite.
Hence, our problem can be mapped onto a semidefinite programming (SDP) problem. 
In this work, however, we do not optimize the coefficients  $p_{\scriptscriptstyle I}, c_{\scriptscriptstyle k}$ simultaneously.
Instead, we successively choose the most dominant operators $E_{ \scriptscriptstyle i}$ with Chi matrices $B_{\scriptscriptstyle i}$ describing the Kraus operators of the approximated Kraus channel.
We find that the most dominant contributions are characterized by the Kraus operators from Eq. \eqref{eq: cnot kraus ops}.
For each operator $E_{\scriptscriptstyle i}$, we maximize the coefficient $c_{\scriptscriptstyle i}$ such that the remaining part $A_{\scriptscriptstyle i} - c_{\scriptscriptstyle i}B_{\scriptscriptstyle i} \succcurlyeq 0$ of the channel is positive semidefinite and minimal. 
For each step $i$, we map the problem to a generalized eigenvalue problem of the form 
\begin{equation}
    \label{eq: A - cB}
    \left(A_{\scriptscriptstyle i} - c_{\scriptscriptstyle i}B_{\scriptscriptstyle i} \right)x_{\scriptscriptstyle i} =  0
\end{equation}
with the maximal $c_{\scriptscriptstyle i}$ for the eigenvector $x_{\scriptscriptstyle i}$. 

In step 0, for example, we set $A_{\scriptscriptstyle 0} = \chi$ and $E_{\scriptscriptstyle 0} = \mathbbm{1}\mathbbm{1}$, since we assume that in most
cases, the logical CNOT$_{\scriptscriptstyle L}$ gate does not introduce any errors in the output state. 
We solve the corresponding eigenvalue problem Eq. \eqref{eq: A - cB} for the maximum coefficient $c_{\scriptscriptstyle 0}$.

In step $i + 1$, we have $A_{\scriptscriptstyle i+1} = A_{\scriptscriptstyle i} - c_{\scriptscriptstyle i}B_{\scriptscriptstyle i}$ with the previously determined maximal $c_{\scriptscriptstyle i}$.
$B_{\scriptscriptstyle i+1}$ is the Chi matrix of the next dominant operator $E_{\scriptscriptstyle i+1}$ in our noise channel of Eq. \eqref{eq: approx kraus channel}. 

Following this procedure, we determine the coefficient $p_{\scriptscriptstyle I}$ of the identity $\mathbbm{1}\mathbbm{1}$ and the coefficients $c_{\scriptscriptstyle i}$ of the five Kraus operators from Eq. \eqref{eq: cnot kraus ops} approximating the noise channel of the logical CNOT$_{\scriptscriptstyle L}$ gate.
The rates of the Kraus operators are plotted in Fig.~\ref{fig: noise model}(f).  

To verify that the noise channels correctly describe the logical noise model of the circuits, we conduct a consistency check as explained in Sec.~\ref{sec: noise model}.
We find that the approximated Kraus channel as in Eq.~\eqref{eq: approx kraus channel} with the operators from Eq.~\eqref{eq: cnot kraus ops} is a valid approximation of the noise model of the logical CNOT$_{\scriptscriptstyle L}$ gate, reproducing our numerical results.

\bibliographystyle{apsrev4-2-author-truncate}
\bibliography{manuscript}

\end{document}